%% file: queue_position_paper.tex
\documentclass[11pt,a4paper]{article}

\usepackage[T1]{fontenc}
\usepackage[utf8]{inputenc}
\usepackage{lmodern}
\usepackage[margin=1in]{geometry}
\usepackage{amsmath,amssymb}
\usepackage{booktabs}
\usepackage{array}
\usepackage{graphicx}
\usepackage{xcolor}
\usepackage{tikz}
\usetikzlibrary{arrows.meta, positioning, calc, decorations.pathreplacing}
\usepackage{hyperref}
\usepackage{microtype}
\usepackage[section]{placeins}

\definecolor{uclblue}{rgb}{0.0,0.2,0.4}
\definecolor{uclgold}{rgb}{0.8,0.6,0.1}
\definecolor{bidc}{rgb}{0.30,0.55,0.85}
\definecolor{askc}{rgb}{0.88,0.40,0.38}

\title{Online Queue-Position Estimation from Level-2 Order Books\\Using Level-3 Supervision}
\author{
  Nick Firoozye \qquad Philip Treleaven \\
  \small Department of Computer Science / Financial Computing \\
  \small University College London
}
\date{\today}

\begin{document}
\maketitle

\begin{abstract}
Passive limit-order execution depends on the volume resting ahead in the price-level queue, which is exact in order-by-order (Level-3, L3) feeds but unobservable in aggregated depth-by-price (Level-2, L2) feeds. Existing L2 backtesters and execution engines either assume fixed heuristics based on queue fraction or ignore cancellations altogether. We cast L2 queue-position tracking as an online estimation problem supervised by L3 ground-truth labels via sequential imitation learning (DAgger), subject to an $O(1)$ per-event, sub-microsecond latency budget. Using the formally verified Rocq/OCaml matching engine of the Verified Market Simulator (Litchev et al., 2026) to reconstruct exact L3 queue states, we evaluate the approach across 71 US equities (balanced across large-, mid-, and small-tick regimes) and CME E-mini S\&P~500 (ES) futures. We show that a single L2-observable signal---matching a cancellation's size against recent additions at the level, which identifies fleeting orders behind the resting order---drives most of the accuracy gain over fixed rules. Weighting the training loss by queue-position impact $d/(Q-s)$ resolves the misalignment between cancel classification and position tracking, cutting median position error across the 71-stock panel from $6.57\%$ (best fixed rule) to $2.98\%$, with a $0.0550$ Brier score on non-boundary interior cancellations. We also document how fixed-depth truncation (\texttt{L10}) induces spurious non-FIFO execution appearances when intraday range exceeds visible depth, and quantify how snapshot coalescing ($1$--$100$\,ms) degrades size-matching accuracy.
\end{abstract}

\section{Introduction}

In a price-time priority limit order book, a passive order fills only after all volume ahead of it at the same price level executes or cancels. Knowing this queue position $A_t$ governs fill probability, adverse selection, and cancel-or-cross decisions (Moallemi and Yuan, 2017). When order-by-order (L3) market data is available, $A_t$ is known deterministically by tracking individual order identifiers.

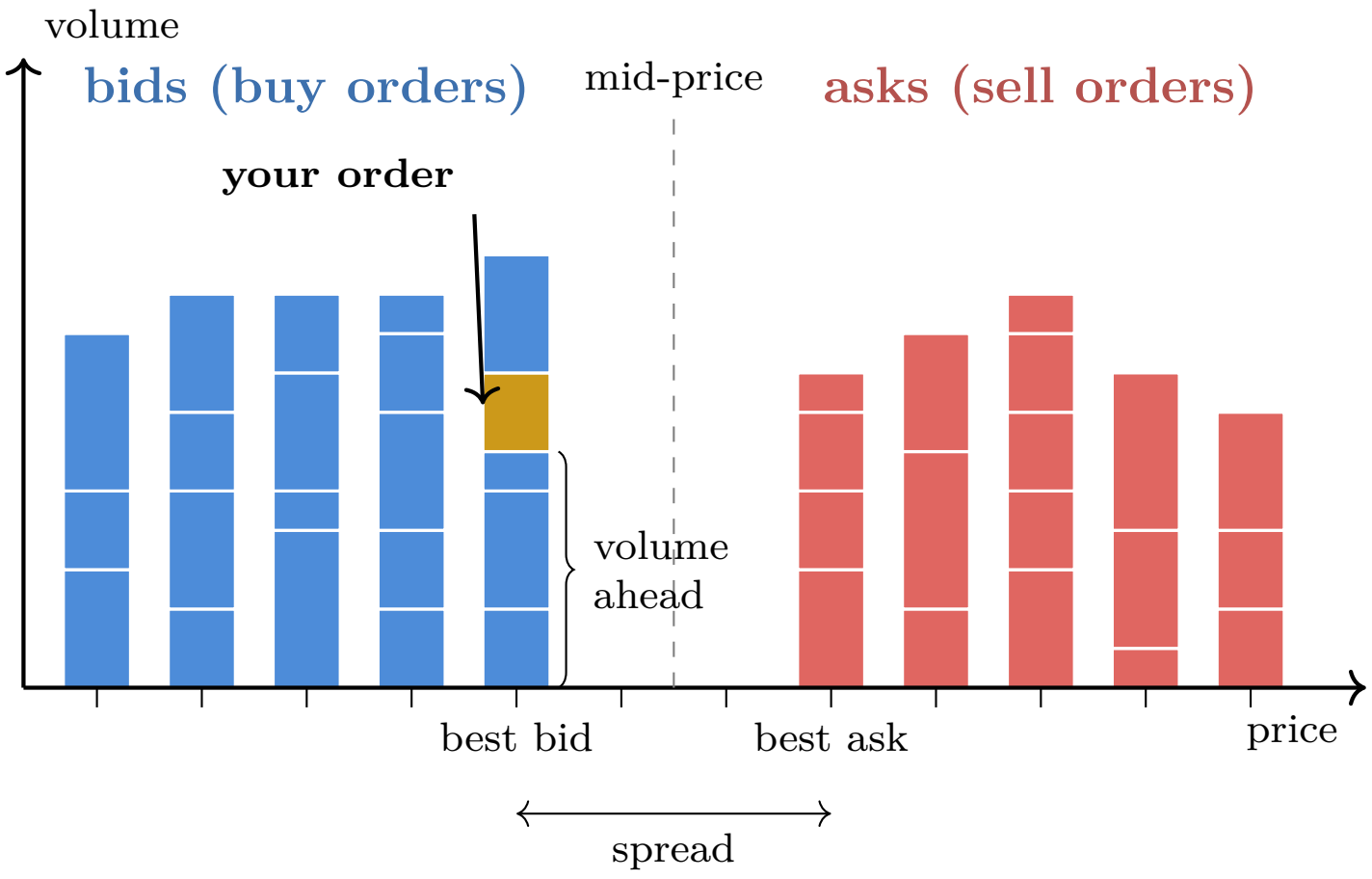
\begin{figure}[t]
\centering
\input{fig_lob.tex}
\caption{Limit order book anatomy. Resting bids and asks sit at discrete price ticks; within each price level, orders are queued in strict time priority. L2 feeds report only total depth per price level.}
\label{fig:lob}
\end{figure}

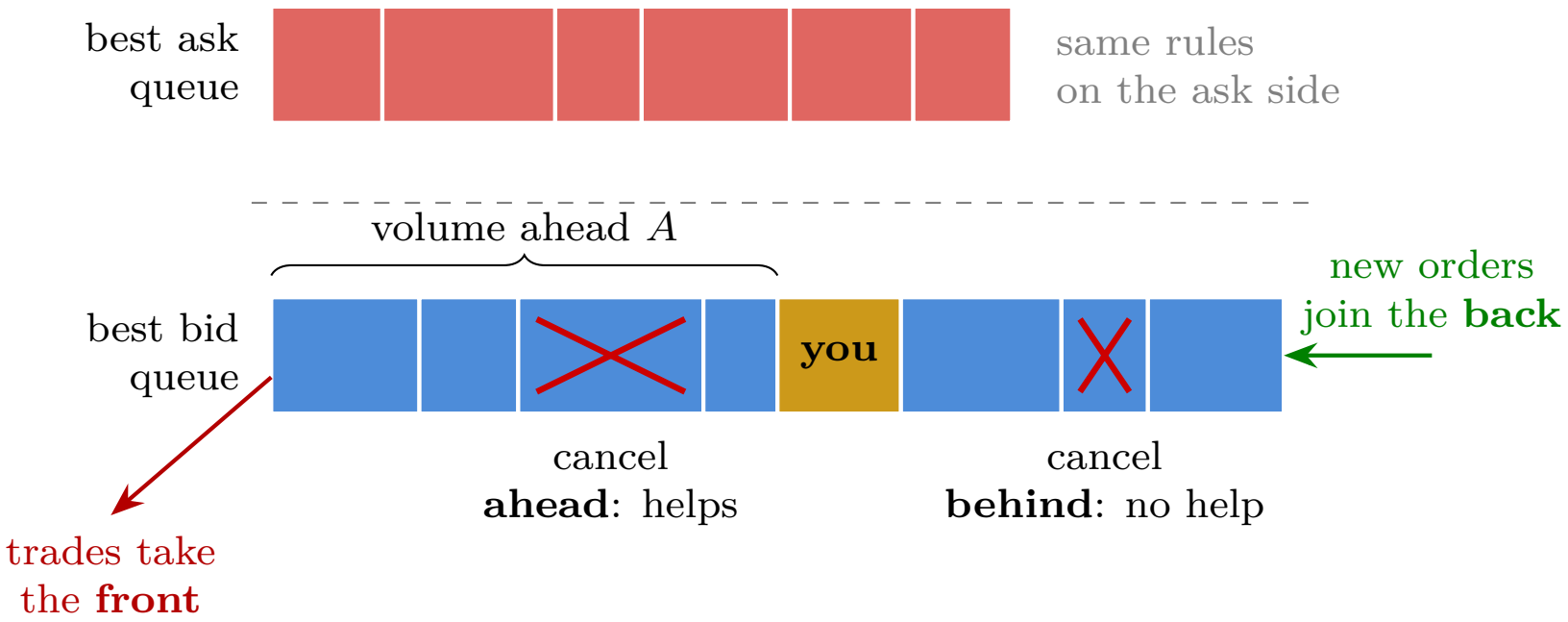
\begin{figure}[h]
\centering
\input{fig_touch_queues.tex}
\caption{L3 shows individual resting orders at the touch, making volume ahead $A$ exact. L2 shows only level totals: trades take from the front and adds join behind, whereas cancellations are ambiguous.}
\label{fig:touch}
\end{figure}

In practice, many trading desks, smart order routers, and backtesting frameworks operate on aggregated Level-2 (L2) depth-by-price feeds rather than L3 feeds. Four structural constraints explain why L2 remains standard even where L3 exists: (i) several major venues---including European fixed-income futures (Eurex Bund, BTP, OAT), FX ECNs (many of which also disseminate snapshot-conflated updates, see Section~\ref{sec:conflation}), and most cryptocurrency exchanges---do not disseminate L3 feeds; (ii) exchange L3/MBO feeds carry substantially higher licensing fees; (iii) L3 message rates and per-order state tables impose 5--20$\times$ higher bandwidth, storage, and memory overhead, whereas L2 delivers faster processing times, lower computational and storage costs, and far simpler book-state engineering; and (iv) multi-venue routers and cross-asset backtesting engines commonly normalise heterogeneous venues onto a common L2 schema (even frameworks that also support L3, such as \texttt{hftbacktest} and \texttt{NautilusTrader}, rely on L2 queue heuristics wherever L3 is unavailable). Figure~\ref{fig:lob} illustrates the standard price-time priority limit order book structure, and Figure~\ref{fig:touch} contrasts L3 order-level visibility against L2 level-aggregated totals at the touch.

On L2, a volume increase at the resting order's price represents new liquidity joining behind it, and a visible trade execution generally consumes liquidity from the front (Figure~\ref{fig:touch}). A cancellation (depth decrease without a trade), however, is ambiguous: it reduces $A_t$ if and only if the cancelled order sat ahead of the resting order. This paper studies \textbf{online estimation} of current displayed volume ahead $\hat A_t$ from L2 events (as distinct from forecasting $\hat A_{t+\Delta}$ or fill probability over a future horizon), using historical L3 feeds offline as an exact teacher.

Our main contributions are threefold:
\begin{enumerate}
  \item \textbf{L3-supervised online L2 estimation:} Using real resting limit orders as unassailable probes in full-depth NASDAQ LOBSTER and CME Databento MBO replays---cross-checked against the formally verified Rocq/OCaml engine of the Verified Market Simulator (VMS; Litchev et al., 2026)---we train lightweight $O(1)$ estimators via DAgger (Ross et al., 2011) and show that weighting training rows by queue-position impact $d/(Q-s)$ aligns cancel classification with rollout position accuracy.
  \item \textbf{The size-match mechanism:} Feature ablation across equities and futures shows that matching a cancellation size against a 32-slot buffer of recent additions (capturing fleeting liquidity; Hasbrouck and Saar, 2009) is the primary L2 signal. A two-constant size-match rule already achieves $3.1\%$ position error on AAPL and $4.50\%$ median across 71 stocks, while a 16-unit MLP reaches $2.98\%$ and a logistic model runs in $73$\,ns per model call ($289$\,ns per cancel end to end) in OCaml.
  \item \textbf{Empirical boundaries and data-engineering diagnostics:} Across 71 US equities stratified by tick regime, we tie model error to microstructure characteristics (notably non-FIFO trade share $\phi$, cancel-to-trade churn, and spread in ticks), resolve a major \texttt{L10} non-FIFO artefact using full-depth (\texttt{L0}) replays on \texttt{BAC}, \texttt{INTC}, and \texttt{CSCO}, and measure how snapshot conflation ($1$--$100$\,ms) degrades event-by-event size matching.
\end{enumerate}

\section{Related Work}

Literature and practitioner tools on order-book queue position fall into three strands:
\begin{itemize}
  \item \textbf{L3 queue valuation and fill modelling:} Moallemi and Yuan (2017) value resting queue positions on NASDAQ ITCH data, and Guo et al.\ (2015) study single-order queue dynamics. Lo et al.\ (2002), Maglaras et al.\ (2022), and Arroyo et al.\ (2024) model time-to-fill and survival probabilities using order-by-order L3 features. Unlike these studies, we do not assume L3 is observed live; L3 is used strictly offline to supervise an L2-only estimator.
  \item \textbf{Stochastic LOB queueing models:} Cont et al.\ (2010), Huang et al.\ (2015), and Muni Toke and Yoshida (2020) model level arrival and cancellation intensities as state-dependent queues. These provide parametric models of book dynamics rather than per-event online tracking of $\hat A_t$ on L2.
  \item \textbf{Heuristic and probabilistic L2 rules:} Practitioner estimators such as Rigtorp (2013), \texttt{hftbacktest} ($P(\text{ahead}) = f(F)/(f(F)+f(B))$ with $f(x) \in \{x, x^2, x^3, \log(1+x)\}$), and Databento's power-law example ($x^{1/(1+k)}$) depend solely on where an order sits in the queue ($F, B$), ignoring \emph{what} was cancelled.
\end{itemize}

\section{Data, Ground-Truth Labelling, and Depth Truncation}

\subsection{Probe Sampling and Verified Replay Infrastructure}
We replay historical L3 messages and sample 1-in-5 real limit orders (deterministically by order ID) submitted during regular trading hours (09:30--16:00) within the top five price levels on their side. Each probe is followed until it fills, is cancelled/deleted, leaves the visible window (in truncated \texttt{L10} data), or reaches the close. At every event at the probe's price, we record the L2-observable state and the exact L3 volume ahead $A_t$ plus a binary label $y_t \in \{0,1\}$ indicating whether each cancellation or trade came from ahead of the probe. Ground-truth queue reconstruction and OCaml estimator parity are anchored in the formally verified Rocq/OCaml matching engine of VMS (Litchev et al., 2026), whose size-augmented tree queue preserves \texttt{ValidBook} and queue-position invariants across full-day replays.

\subsection{Full Depth, Priority Keys, and Pre-Open State}
Three data findings govern ground-truth accuracy on AAPL (3--7 Aug 2026, full depth, 988,914 probes, 2,771,816 cancels):
\begin{enumerate}
  \item \textbf{Depth truncation creates ghost orders:} On a 50-level AAPL file reconstructed naively, $41\%$ of visible executions appeared not to hit the front of the queue because orders drifting outside the top 50 were never removed; on full-depth (\texttt{L0}) data starting from an empty pre-market book at 06:55, this drops to $0.7\%$.
  \item \textbf{Priority by order ID:} Ranking orders by exchange order ID rather than first display appearance increases front-of-queue execution consistency from $98.0\%$ to $99.3\%$.
  \item \textbf{Pre-06:55 book state:} Across AAPL 3, 6, and 7 Aug 2026, starting from an empty book at 06:55 produced zero unknown-order anomalies and only $11$--$18$ negative-ahead events out of $401\text{k}$--$828\text{k}$ cancels ($<0.004\%$).
\end{enumerate}

\subsection{\texttt{L10} Censoring and the $\text{ADR}_{\text{ticks}}$ Truncation Artefact}
For our 71-stock cross-section, LOBSTER data is available at 10 levels (\texttt{L10}, Mar--Jun 2026). To prevent ghost orders, we censor a probe the moment its price exits the top-10 window. Validated on AAPL 6 Aug 2026 cut to 10 levels, censored \texttt{L10} matches full-depth cancel labels $100\%$ and $A_t$ $99.999\%$ while covering $82\%$ of cancels ($4\%$ of probes censored).

However, comparing \texttt{L10} against new 5-day full-depth (\texttt{L0}, 3--7 Aug 2026) replays on \texttt{CSCO} (350k probes), \texttt{INTC} (1.59M probes), and \texttt{BAC} (158k probes) reveals that visible trade FIFO share $\phi$ is substantially higher on full depth: \texttt{BAC} rises from $\phi = 0.75$ (\texttt{L10}) to $\phi = 0.9135$ (\texttt{L0}), and \texttt{INTC} from $0.85$ to $0.9538$ (\texttt{CSCO} $0.9733$, \texttt{AAPL} $0.9814$). Whenever a stock's average daily range in ticks ($\text{ADR}/\text{tick}$) greatly exceeds the visible depth $N$, resting prices drift out of view and back, creating spurious non-FIFO appearances. Roughly two-thirds of the low $\phi$ observed in large-tick \texttt{L10} feeds is a truncation artefact, leaving a genuine $5$--$9\%$ non-FIFO residual on full depth (Table~\ref{tab:l0_vs_l10}).

\begin{table}[h]
\centering
\caption{Truncated (\texttt{L10}, Mar--Jun 2026) versus full-depth (\texttt{L0}, 3--7 Aug 2026) visible-trade FIFO share $\phi$, together with \texttt{L0} mean spread and level depth.}
\label{tab:l0_vs_l10}
\small
\begin{tabular}{lrrrr}
\toprule
\textbf{Ticker} & $\phi_{\text{\texttt{L10}}}$ & $\phi_{\text{\texttt{L0}}}$ & \textbf{Mean spread (ticks)} & \textbf{Mean depth (shares)} \\
\midrule
AAPL & 0.97 & \textbf{0.9814} & 2.91 & 425 \\
CSCO & --- & 0.9733 & 2.39 & 268 \\
INTC & 0.85 & 0.9538 & 2.38 & 514 \\
BAC  & 0.75 & 0.9135 & 1.29 & 1,031 \\
\bottomrule
\end{tabular}
\end{table}

\section{Methodology}

\subsection{Online $O(1)$ Estimator}
Per resting order of size $s$, the estimator maintains one scalar $\hat A_t$ and a 32-slot ring buffer of add sizes seen since joining ($V_{\text{pend}}$):
\begin{itemize}
  \item \textbf{Join:} $\hat A_0 = Q_{\text{before}}$.
  \item \textbf{Add ($\Delta Q > 0$):} push $d = \Delta Q$ to the 32-slot buffer; $\hat A_t$ unchanged.
  \item \textbf{Visible trade ($\Delta Q < 0$, trade):} $\hat A_t \leftarrow \hat A_t - \phi d$ (default $\phi = 1$, or learned print model $p_{\text{print}} d$).
  \item \textbf{Ambiguous cancel ($\Delta Q < 0$, no trade):} $\hat A_t \leftarrow \hat A_t - p_\theta(f_t)\, d$; if $d$ matches a buffered add, pop it.
  \item \textbf{Clamp:} $0 \le \hat A_t \le \max(0, Q_{\text{after}} - s)$ after every event.
\end{itemize}

At each cancel, 11 L2-observable features $f_t$ are computed in $O(1)$ time: estimated fraction ahead $\hat A_t/\max(1, Q-s)$, binary size match $\mathbb{1}\{d \in \text{pending}\}$, pending-add fraction $\min(1, V_{\text{pend}}/\max(1,Q-s))$, relative cancel $d/Q$, $\log(1+Q)$, clipped distance from best quote, $\log(1 + \text{age}_{\text{ms}})$, BBO volume imbalance, clipped spread in ticks, $\log(1+s)$, and round-lot indicator $\mathbb{1}\{d \bmod 100 = 0\}$.

\subsection{DAgger Training and Impact-Weighted Loss}
Because $\hat A_t / (Q - s)$ depends on the estimator's own past predictions, training on true $A_t$ compounds errors during live rollout. We train over 3 DAgger passes (Ross et al., 2011), rolling out pass 0 with the proportional rule and refitting on aggregated rollout states.

Standard binary cross-entropy weights every cancel equally, whereas rollout position error $|\hat A_t - A_t|/(Q - s)$ scales linearly with cancel size $d/(Q-s)$. We therefore evaluate both unweighted training and \textbf{impact-weighted training} with sample weight $w_t = d / \max(1, Q - s)$.

\section{Single-Asset Results, Ablation, and Latency}

\subsection{AAPL Full-Depth Benchmark}
Table~\ref{tab:aapl} reports out-of-sample results on AAPL (train 3--5 Aug, test 6--7 Aug 2026: 332,590 probes, 840,044 cancels, $24.7\%$ ahead). Every pure L2 queue rule (\texttt{Proportional}, \texttt{Power}, \texttt{Log}, \texttt{Optimistic}) performs worse than \texttt{Pessimistic} ($\theta = 0, \phi = 1$; $7.2\%$) on mean position error. Note the distinction between \texttt{Pessimistic} ($\theta = 0, \phi = 1$), which credits zero cancellations ahead but still credits same-price visible trades from the front (so passive fills occur at the resting price), and \texttt{Extreme pessimistic} ($\theta = 0, \phi = 0$; $7.7\%$), a strict trade-through rule that credits neither cancellations nor same-price trades and only fills when the market trades through the level. Learned models cut error by $2$--$4.5\times$, with the 16-unit MLP reaching $2.8\%$ ($0.018$ Brier).

\begin{table}[h]
\centering
\caption{AAPL out-of-sample results (test 6--7 Aug 2026, full depth). Position error is $|\hat A - A|/(Q-s)$.}
\label{tab:aapl}
\small
\begin{tabular}{lrrrr}
\toprule
\textbf{Model} & \textbf{Brier} & \textbf{Log-loss} & \textbf{Mean err (\%)} & \textbf{p90 (\%)} \\
\midrule
Pessimistic ($\theta=0, \phi=1$) & 0.247 & 3.415 & 7.2 & 24.7 \\
Trade-through ($\theta=0, \phi=0$) & 0.247 & 3.415 & 7.7 & 27.1 \\
Proportional ($f(x)=x$) & 0.149 & 0.470 & 10.2 & 36.1 \\
Power $x^2$ / $x^3$ (\texttt{hftbacktest}) & 0.163 / 0.172 & --- & 9.8 / 9.6 & 35.2 / 34.8 \\
Log $\log(1+x)$ (\texttt{hftbacktest}) & 0.134 & --- & 10.4 & 37.0 \\
Optimistic ($p=1$) & 0.753 & 10.401 & 12.6 & 50.0 \\
\midrule
Lookup table (108 cells) & 0.021 & 0.089 & 3.9 & 11.0 \\
Logistic regression (11 features) & 0.021 & 0.094 & 3.1 & \textbf{6.4} \\
Logistic + 64 RFF & 0.020 & 0.085 & 3.2 & 7.7 \\
MLP (16 hidden units) & \textbf{0.018} & \textbf{0.073} & \textbf{2.8} & 7.1 \\
\bottomrule
\end{tabular}
\end{table}

\subsection{Feature Attribution and the Two-Constant Size-Match Rule}
\begin{figure}[h]
\centering
\includegraphics[width=\textwidth]{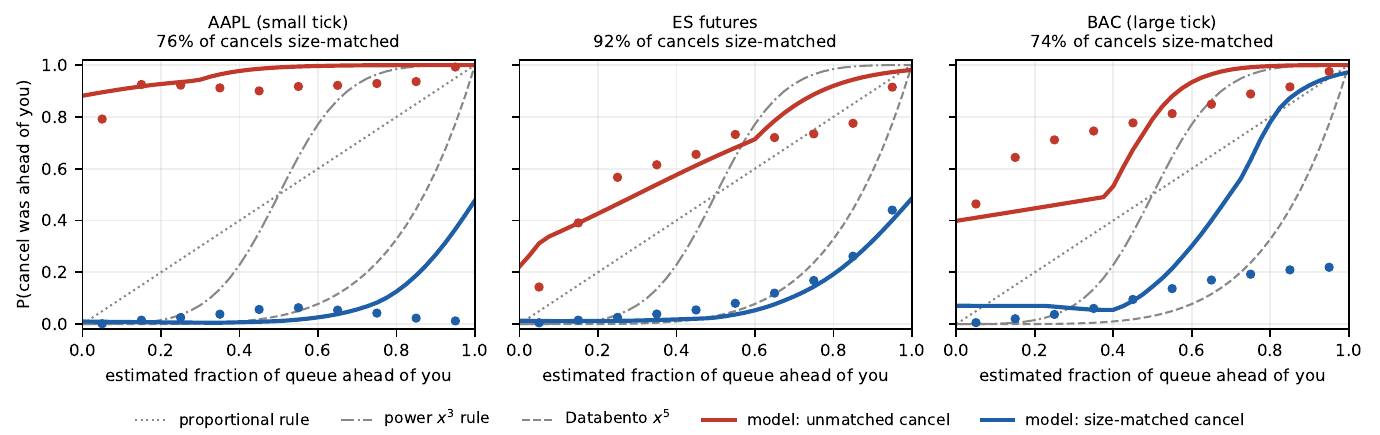}
\caption{Model response curves (lines) and observed test-set share of cancels ahead (dots) for size-matched versus unmatched cancels across AAPL, ES, and BAC. Fixed rules (grey) collapse both regimes onto one curve.}
\label{fig:curves}
\end{figure}

Dropping one feature at a time (2-pass MLP, 300k cancels; Table~\ref{tab:ablation}) shows that \textbf{size match} is the dominant feature across every market: removing it raises position error by $+3.6$\,pp on AAPL ($3.1\% \to 6.7\%$), $+2.8$\,pp on BAC ($4.4\% \to 7.2\%$), and $+1.8$\,pp on ES ($6.0\% \to 7.8\%$)---a $30$--$116\%$ jump. Time since joining is second ($+0.4$ to $+0.6$\,pp), and relative cancel size $d/Q$ matters in futures ($+1.2$\,pp) and large-tick equities ($+0.9$\,pp). A two-constant rule using only size match ($p_{\text{matched}} = 0.025$, $p_{\text{unmatched}} = 0.953$ on AAPL) matches the 2-pass MLP on AAPL at $3.12\%$ mean error ($5.86\%$ p90). Figure~\ref{fig:curves} illustrates why size matching separates cancels behind the queue from cancels ahead across AAPL, ES, and BAC.

\begin{table}[h]
\centering
\caption{Variable importance measured on queue-position error (2-pass MLP, 300k cancels). Each row retrains with one feature held constant and reports the change in mean position error (pp).}
\label{tab:ablation}
\small
\begin{tabular}{lrrr}
\toprule
\textbf{Position error (\%)} & \textbf{AAPL} & \textbf{ES} & \textbf{BAC} \\
\midrule
Full model (MLP, all 11 features) & 3.1 & 6.0 & 4.4 \\
\midrule
\multicolumn{4}{l}{\emph{Retrained without one feature: change (pp)}} \\
\textbf{Size match} & \textbf{+3.6} & \textbf{+1.8} & \textbf{+2.8} \\
Time since joining & +0.4 & +0.6 & +0.6 \\
Cancel size / queue & $-0.2$ & +1.2 & +0.9 \\
Volume added behind you & $-0.1$ & +0.7 & 0.0 \\
Estimated fraction ahead & +0.1 & $-0.6$ & 0.0 \\
Other six features & $\pm$0.2 & $\pm$1.2 & $\pm$0.2 \\
\midrule
Size-match rule (2 constants, no model) & 3.1 & 7.6 & 6.5 \\
Best fixed rule & 7.2 & 8.2 & 6.5 \\
\bottomrule
\end{tabular}
\end{table}

\subsection{Sub-Microsecond OCaml Latency}
Compiled with OCaml 5.2.0 and pinned to a single core on an Intel Xeon Gold 5118 (2.30\,GHz; AAPL 6 Aug only, 438,590 cancels, median of 3 \texttt{qsub} runs $\times$ 9 repetitions, zero per-event allocation), Table~\ref{tab:latency} reports model-call and end-to-end replay cost per cancellation. Note that Table~\ref{tab:latency} reports the single-day 6 Aug 2026 benchmark ($2.4\%$ for the MLP), whereas Table~\ref{tab:aapl} averages over the full two-day 6--7 Aug out-of-sample test ($2.8\%$). Logistic regression offers the strongest speed--accuracy trade-off: within $0.5$\,pp of the 16-unit MLP at roughly a quarter of its model-call latency ($73$\,ns vs.\ $307$\,ns). Random Fourier features are dominated by 64 cosine evaluations and add no accuracy over plain logistic regression.

\begin{table}[h]
\centering
\caption{Accuracy vs.\ nanoseconds in OCaml 5.2.0 (AAPL 6 Aug 2026 only, 438,590 cancels, pinned single core).}
\label{tab:latency}
\small
\begin{tabular}{lrrr}
\toprule
\textbf{Model} & \textbf{Model call (ns)} & \textbf{Replay cost (ns/cancel)} & \textbf{Pos.\ error (\%)} \\
\midrule
Fixed rules & $\approx$18 & $\approx$225 & 7.2--12.0 \\
Lookup table (108 cells) & \textbf{57} & \textbf{267} & 3.5 \\
Logistic regression & 73 & 289 & 2.9 \\
MLP, 16 hidden units & 307 & 534 & \textbf{2.4} \\
Logistic + 64 RFF & 3,911 & 4,086 & 2.9 \\
\bottomrule
\end{tabular}
\end{table}

\subsection{Queue-Bucket Error and Trade-Print Models ($\phi < 1$)}
Aggregate position error can mask where in the queue an estimator fails. Table~\ref{tab:buckets} decomposes mean position error by true queue bucket on AAPL and ES. Near the front of the queue (front $10\%$), \texttt{Pessimistic} performs poorly ($12.5\%$ on AAPL, $7.2\%$ on ES) because it refuses to credit cancellations ahead, whereas \texttt{Proportional} fails badly in the back half ($14.7\%$ on AAPL, $20.8\%$ on ES) by crediting cancels ahead that actually come from behind. The learned MLP remains accurate across all three regions ($2.2$--$3.5\%$ on AAPL; $2.9$--$6.7\%$ on ES).

\begin{table}[h]
\centering
\caption{Mean position error (\%) by true queue-position bucket on AAPL (full depth) and ES (Databento MBO). Best model in each bucket is highlighted.}
\label{tab:buckets}
\small
\resizebox{\textwidth}{!}{%
\begin{tabular}{llrrrrr}
\toprule
\textbf{Market} & \textbf{Queue bucket} & \textbf{Share} & \textbf{Trade-through} & \textbf{Pessimistic} & \textbf{Proportional} & \textbf{Learned MLP} \\
\midrule
AAPL & Front 10\%  & 40\% & 13.4 & 12.5 & 3.3  & \textbf{2.2} \\
     & 10--50\%    & 16\% & 9.9  & 8.7  & 12.6 & \textbf{3.5} \\
     & Back half   & 44\% & 1.9  & \textbf{1.7} & 14.7 & 2.3 \\
\midrule
ES   & Front 10\%  & 20\% & 11.9 & 7.2  & 3.3  & \textbf{2.9} \\
     & 10--50\%    & 42\% & 13.5 & 10.7 & 19.4 & \textbf{6.7} \\
     & Back half   & 38\% & 6.9  & 5.9  & 20.8 & \textbf{4.7} \\
\bottomrule
\end{tabular}}
\end{table}

Second, our baseline assumes visible trades always consume liquidity from the front ($\phi = 1$). On \texttt{L10} equities where $\phi < 1$ (either from hidden/iceberg replenishment or depth truncation), replacing $\phi = 1$ with a learned trade-print probability $p_{\text{print}}$ further lowers position error (Table~\ref{tab:prints}): on \texttt{BAC} ($\phi_{\text{\texttt{L10}}} = 0.75$), error falls from $3.91\%$ to $3.69\%$, and on \texttt{PFE} from $4.35\%$ to $4.14\%$, whereas on AAPL ($\phi = 0.97$) $\phi = 1$ is already optimal ($2.83\%$).

\begin{table}[h]
\centering
\caption{Learned trade-print model across six markets (all using the AAPL MLP cancel model on \texttt{L10} data). Best value per market is highlighted.}
\label{tab:prints}
\small
\begin{tabular}{lrrrr}
\toprule
\textbf{Market} & $\phi$ & $\phi = 1$ \textbf{err (\%)} & \textbf{Best fixed $\phi$ err (\%)} & \textbf{Learned print err (\%)} \\
\midrule
AAPL & 0.97 & \textbf{2.83} & \textbf{2.83} ($\phi=1$) & \textbf{2.83} \\
BAC  & 0.75 & 3.91 & 3.83 ($\phi=0$) & \textbf{3.69} \\
PFE  & 0.83 & 4.35 & 4.35 ($\phi=1$) & \textbf{4.14} \\
KO   & 0.84 & 4.48 & 4.48 ($\phi=1$) & \textbf{4.34} \\
INTC & 0.85 & 4.15 & 4.15 ($\phi=1$) & \textbf{4.02} \\
F    & 0.89 & 7.44 & 7.44 ($\phi=1$) & \textbf{7.29} \\
\bottomrule
\end{tabular}
\end{table}

\section{Cross-Sectional Universality: 71 US Equities and Futures}

\subsection{71-Stock Panel and Impact-Weighted Training}
We evaluate 72 US equities over 30 trading days (Mar--Jun 2026; 20 train, 10 test). One ticker (\texttt{EXAS}) had only 16 trading days in the window and was excluded, leaving \textbf{71 stocks} balanced across large-tick ($<1.5$ ticks spread, $n=27$), mid-tick ($1.5$--$5$, $n=16$), and small-tick ($>5$, $n=28$) regimes.

Table~\ref{tab:panel71} summarises median position error across the 71 stocks. Unweighted \texttt{Own MLP} beats the best fixed rule on all 71 stocks (median gain $1.96\times$), while \texttt{AAPL MLP} transfers well ($3.47\%$, matching or beating \texttt{Own MLP} on 50 of 71 stocks). Crucially, \textbf{impact-weighted training} (\texttt{w\_mlp16}) beats unweighted \texttt{Own MLP} in every tick regime, reducing overall median error from $3.64\%$ to $2.98\%$. Excluding deterministic boundary cancels ($\hat A_t = 0$ or $\hat A_t = Q - s$, $34.3\%$ of rows), \texttt{Own MLP} achieves a median interior Brier score of $0.0550$.

\begin{table}[h]
\centering
\caption{71-stock \texttt{L10} panel: median position error (\%), interior Brier, and 10\,ms snapshot error.}
\label{tab:panel71}
\resizebox{\textwidth}{!}{%
\begin{tabular}{lrrrrrrrrr}
\toprule
\textbf{Tick regime} & $n$ & \textbf{Pess.} & \textbf{SizeMatch} & \textbf{Pooled} & \textbf{Own MLP} & \textbf{AAPL MLP} & \textbf{Weighted MLP} & \textbf{Int.\ Brier} & \textbf{10\,ms} \\
\midrule
Large ($<1.5$) & 27 & 8.07 & 6.96 & 5.67 & 4.80 & 4.61 & \textbf{4.45} & 0.0569 & 14.31 \\
Mid ($1.5$--$5$) & 16 & 6.72 & 4.10 & 4.45 & 3.70 & 3.65 & \textbf{2.74} & 0.0462 & 10.40 \\
Small ($>5$) & 28 & 4.65 & 2.19 & 1.87 & 1.89 & 1.63 & \textbf{1.54} & 0.0521 & 7.17 \\
\midrule
All & 71 & 6.57 & 4.50 & 3.91 & 3.64 & 3.47 & \textbf{2.98} & 0.0550 & 10.18 \\
\bottomrule
\end{tabular}}
\end{table}

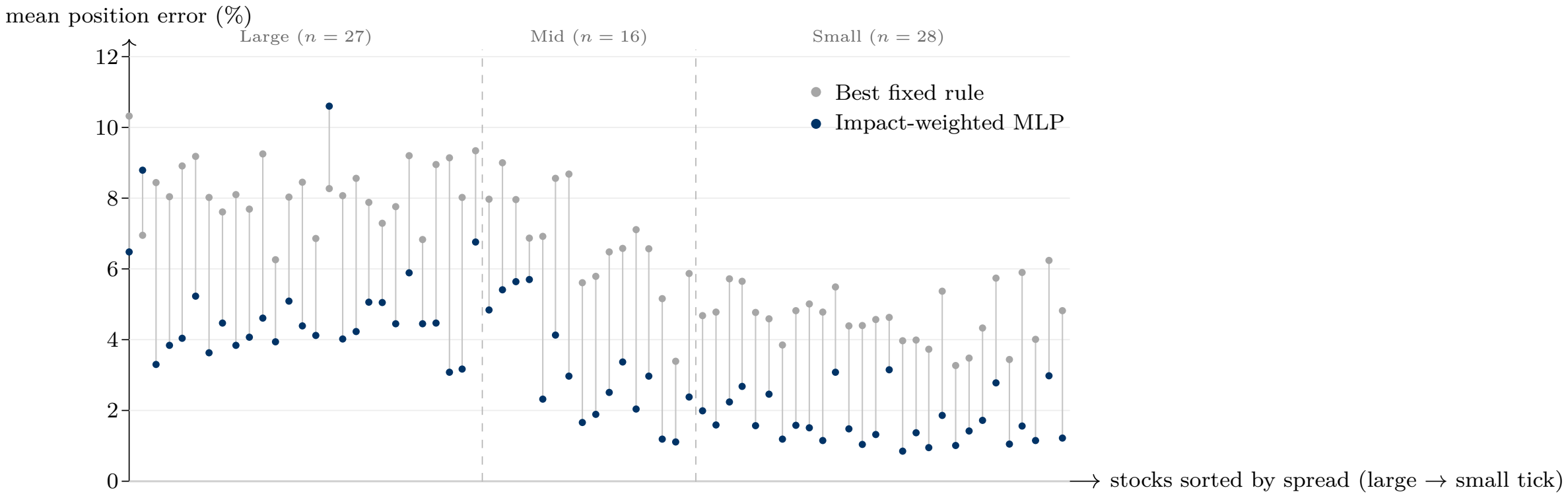
\begin{figure}[t]
\centering
\resizebox{\textwidth}{!}{\input{fig_panel71.tex}}
\caption{71-stock \texttt{L10} panel sorted by mean spread in ticks from large-tick ($<1.5$ ticks, $n=27$) to mid-tick ($1.5$--$5$, $n=16$) and small-tick ($>5$, $n=28$) regimes. Impact-weighted MLP (\texttt{w\_mlp16}) improves on the best fixed rule in 69 of 71 stocks (unweighted \texttt{Own MLP} in 71 of 71).}
\label{fig:panel71}
\end{figure}

Figure~\ref{fig:panel71} plots the stock-by-stock comparison across all 71 equities sorted by spread in ticks. Cross-sectional correlations across the 71 stocks (Table~\ref{tab:determinants}) establish what governs difficulty: non-FIFO trade share $\phi$ ($r = -0.737$) and cancel-ahead share ($r = -0.716$) dominate, followed by mid price ($r = -0.555$), cancel-to-trade ratio ($r = +0.474$), spread in ticks ($r = -0.434$), level depth ($r = +0.366$), and step volatility ($r = -0.300$).

\begin{table}[h]
\centering
\caption{Cross-sectional determinants of queue-position error across the 71-stock \texttt{L10} panel: sample median and Pearson correlation $r$ with \texttt{Own MLP}, \texttt{Weighted MLP}, and \texttt{Pessimistic} errors.}
\label{tab:determinants}
\small
\begin{tabular}{lrrrr}
\toprule
\textbf{Stock characteristic} & \textbf{Median} & $r$ (\textbf{Own MLP}) & $r$ (\textbf{Weighted MLP}) & $r$ (\textbf{Pess.}) \\
\midrule
Non-FIFO trade share $\phi$ & 0.969 & \textbf{$-$0.737} & \textbf{$-$0.677} & $-$0.670 \\
Share of cancels ahead      & 0.351 & $-$0.716 & $-$0.644 & \textbf{$-$0.719} \\
Mid price (\$)              & 82.08 & $-$0.555 & $-$0.549 & $-$0.563 \\
Cancel-to-trade ratio       & 13.85 & $+$0.474 & $+$0.330 & $+$0.391 \\
Mean spread (ticks)         & 2.32  & $-$0.434 & $-$0.407 & $-$0.451 \\
Mean level depth (shares)   & 431.8 & $+$0.366 & $+$0.389 & $+$0.361 \\
Realised step volatility    & 0.018 & $-$0.300 & $-$0.240 & $-$0.371 \\
\bottomrule
\end{tabular}
\end{table}

\subsection{CME E-mini S\&P 500 Futures (Initial Point)}
On one day of Databento MBO for ES (3 Mar 2025; 64,632 probes, 960k cancels, split at 17:45 UTC by join time---note that the ES sample is from 2025 whereas the equity datasets are from 2026, so transfer is evaluated across both asset classes and calendar years), only $12\%$ of cancels are ahead and $\phi = 0.98$. As shown in Table~\ref{tab:es}, the ES-trained MLP and the AAPL logistic model unchanged both achieve $5.2\%$ mean error, versus $8.2\%$ for \texttt{Pessimistic} and $5.7\%$ for the strongest tuned Databento power-law baseline ($1.10\times$ incremental gain).

\begin{table}[h]
\centering
\caption{CME E-mini S\&P 500 (ES) futures results (3 Mar 2025, Databento MBO, test after 17:45 UTC).}
\label{tab:es}
\small
\begin{tabular}{lr}
\toprule
\textbf{Model} & \textbf{Mean error (\%)} \\
\midrule
Trade-through ($\theta=0, \phi=0$) & 10.7 \\
Pessimistic ($\theta=0, \phi=1$) & 8.2 \\
Power $x^3$ (\texttt{hftbacktest}-style) & 11.4 \\
Proportional & 16.8 \\
Optimistic & 22.2 \\
Databento, $k$ tuned & 5.7 \\
\midrule
ES-trained MLP (16) & \textbf{5.2} \\
AAPL logistic, unchanged & \textbf{5.2} \\
\bottomrule
\end{tabular}
\end{table}

\section{Feed Granularity, Downstream Execution, and Extensions}

\subsection{Snapshot-L2 Conflation and Horizon Attenuation}
\label{sec:conflation}
Size matching requires event-by-event L2 updates. Many vendor L2 feeds---and several L2-only venues such as FX ECNs, which batch order-book changes into periodic top-of-book or depth snapshots---conflate updates into fixed-interval buckets ($1$\,ms to $100$\,ms), merging consecutive adds and cancels into a single net depth change $\Delta Q$. In our simulation, each bucket aggregates all adds ($+d$) and trades/cancels ($-d$) into a single net $\Delta Q$ using the bucket-start depth $Q$ and bucket-end BBO state (leaving only the initial join depth $Q_{\text{before}}$ unsnapped to a bucket boundary, a minor one-event idealisation), so all prediction features come strictly from the conflated stream. Table~\ref{tab:conflation} first documents the feed-granularity degradation of the event-trained AAPL MLP across all 71 \texttt{L10} stocks when L2 updates are coalesced into 1\,ms, 10\,ms, and 100\,ms buckets: median error rises from $2.58\%$ at $0$\,ms to $7.83\%$ ($1$\,ms), $10.18\%$ ($10$\,ms), and $13.29\%$ ($100$\,ms) because bucketed net $\Delta Q$ erases individual order sizes, causing \texttt{size match} to fail and visible trades to merge into net drops.

\begin{table}[h]
\centering
\caption{Snapshot-L2 feed-granularity degradation across 71 \texttt{L10} stocks: median position error (\%) of the event-trained AAPL MLP under 0, 1, 10, and 100\,ms coalescing.}
\label{tab:conflation}
\small
\begin{tabular}{lrrrrr}
\toprule
\textbf{Tick regime} & $n$ & \textbf{0\,ms (event)} & \textbf{1\,ms} & \textbf{10\,ms} & \textbf{100\,ms} \\
\midrule
Large ($<1.5$) & 27 & \textbf{4.25} & 14.10 & 14.31 & 15.31 \\
Mid ($1.5$--$5$) & 16 & \textbf{2.54} & 8.07 & 10.40 & 13.31 \\
Small ($>5$) & 28 & \textbf{1.33} & 5.59 & 7.17 & 8.87 \\
\midrule
All & 71 & \textbf{2.58} & 7.83 & 10.18 & 13.29 \\
\bottomrule
\end{tabular}
\end{table}

\begin{figure}[t]
\centering
\resizebox{\textwidth}{!}{\input{fig_conflation.tex}}
\caption{Apples-to-apples conflation comparison when both \texttt{Pessimistic} (dashed) and the best learned MLP (solid; faint lines show individual stocks) run on the same conflated stream across \texttt{L0} (left) and \texttt{L10} (right). Learned models beat \texttt{Pessimistic} at every horizon, while the margin narrows as the bucket widens.}
\label{fig:conflation}
\end{figure}
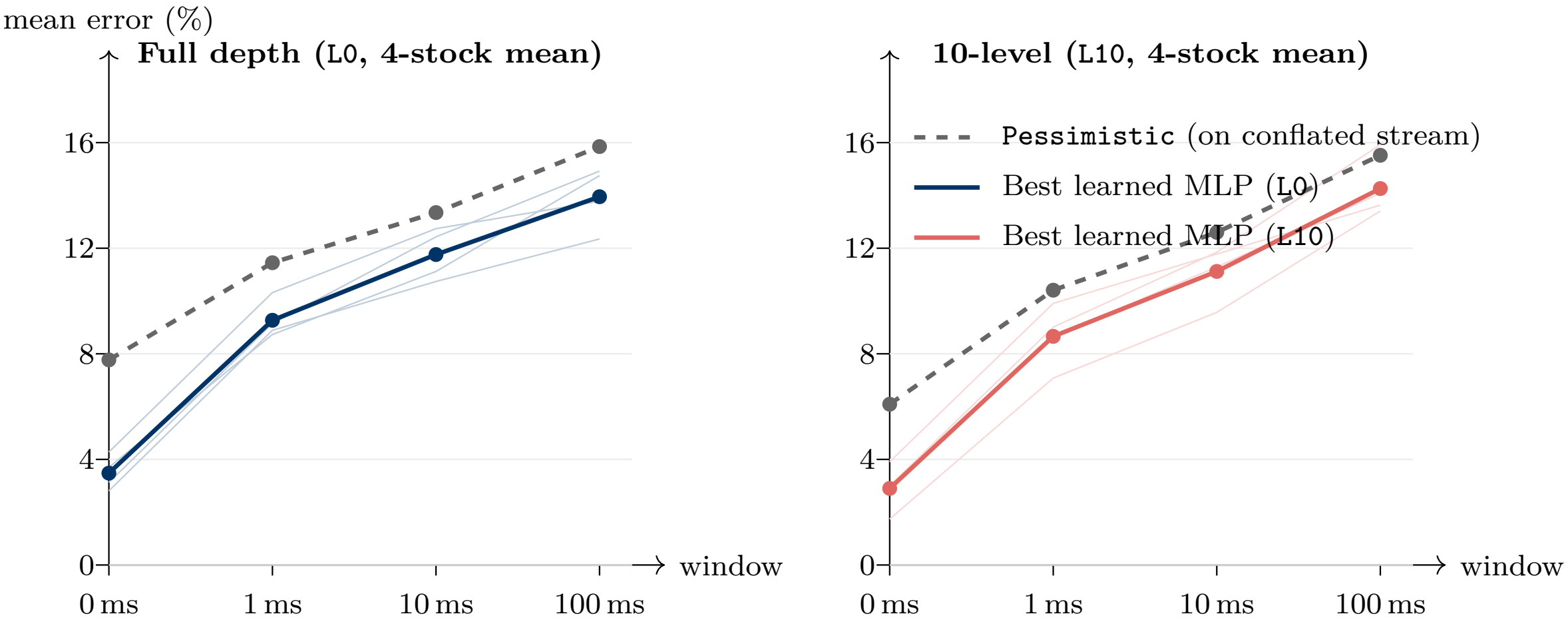

In live deployment on a $1$--$100$\,ms vendor L2 feed, however, both \texttt{Pessimistic} and the learned estimator must run on that same conflated stream (while training can still use historical L3/event-level data or conflated snapshots). Tables~\ref{tab:conflation_native}--\ref{tab:conflation_native_l10} and Figure~\ref{fig:conflation} therefore perform the apples-to-apples comparison across four full-depth (\texttt{L0}) equities (\texttt{AAPL}, \texttt{CSCO}, \texttt{INTC}, \texttt{BAC}; 3 train days, 2 test days) and four \texttt{L10} equities (\texttt{MSFT}, \texttt{CSCO}, \texttt{INTC}, \texttt{BAC}; 20 train days, 10 test days), evaluating \texttt{Pessimistic}, \texttt{Proportional}, event-trained models, and \emph{conflation-native} models retrained via 3-pass DAgger directly on each conflated training stream.

Two practical conclusions follow. First, on the same conflated feed, the learned MLPs \emph{strictly outperform} both deterministic rules (\texttt{Pessimistic} and \texttt{Proportional}) at every horizon across all four stocks, because \texttt{Pessimistic} also degrades under conflation ($10.23$--$17.12\%$) when visible trades merge into net drops. However, the margin narrows considerably as the coalescing window lengthens: whereas the MLP cuts error by $3.40$--$5.72$\,pp ($44$--$65\%$ relative) on event-by-event $0$\,ms data, its lead over the best deterministic rule shrinks to $1.34$--$3.75$\,pp at $1$\,ms, $1.24$--$2.38$\,pp at $10$\,ms, and $0.80$--$2.08$\,pp at $100$\,ms (on \texttt{INTC} at $100$\,ms, $14.75\%$ vs.\ $15.55\%$ for \texttt{Proportional}). Second, conflation-native retraining improves meaningfully on large-tick, deep-queue stocks---cutting error on \texttt{BAC} by $1.74$\,pp at $1$\,ms ($10.32\%$ vs.\ $12.06\%$), $0.95$\,pp at $10$\,ms, and $1.69$\,pp at $100$\,ms, and on \texttt{INTC} by $0.91$\,pp at $1$\,ms and $0.83$\,pp at $10$\,ms---whereas on \texttt{AAPL} and \texttt{CSCO} the event-trained MLP matches or slightly outperforms conflation-native retraining.

\begin{table}[h]
\centering
\caption{Full-depth (\texttt{L0}) conflation-native retraining across four equities (test 6--7 Aug 2026): mean position error (\%) evaluated on each conflated test stream (\texttt{te\_c}). At $0$\,ms, \texttt{Native} coincides with \texttt{Event} (---); under $\ge 1$\,ms conflation, visible trades merge into net drops so \texttt{Trade-through} ($\theta=0,\phi=0$) coincides with \texttt{Pessimistic} ($=$). Best model per ticker and window is highlighted.}
\label{tab:conflation_native}
\small
\begin{tabular}{llrrrr}
\toprule
\textbf{Ticker} & \textbf{Model (on conflated \texttt{L0} stream)} & \textbf{0\,ms (event)} & \textbf{1\,ms} & \textbf{10\,ms} & \textbf{100\,ms} \\
\midrule
AAPL & Trade-through         & 7.70 & $=$ & $=$ & $=$ \\
     & Pessimistic           & 7.23 & 10.23 & 11.98 & 14.59 \\
     & Proportional          & 10.21 & 11.76 & 12.75 & 13.86 \\
     & Event-trained MLP     & \textbf{2.81} & 8.91 & \textbf{10.74} & \textbf{12.35} \\
     & Conflation-native MLP & --- & \textbf{8.89} & 10.87 & 13.33 \\
\midrule
CSCO & Trade-through         & 9.43 & $=$ & $=$ & $=$ \\
     & Pessimistic           & 8.85 & 12.90 & 14.81 & 17.12 \\
     & Proportional          & 10.47 & 13.68 & 15.45 & 17.00 \\
     & Event-trained MLP     & \textbf{3.13} & \textbf{9.15} & \textbf{12.43} & \textbf{14.92} \\
     & Conflation-native MLP & --- & 10.27 & 13.15 & 15.63 \\
\midrule
INTC & Trade-through         & 7.51 & $=$ & $=$ & $=$ \\
     & Pessimistic           & 7.32 & 10.43 & 12.51 & 16.15 \\
     & Proportional          & 10.86 & 12.77 & 13.87 & 15.55 \\
     & Event-trained MLP     & \textbf{3.70} & 9.64 & 11.95 & 14.76 \\
     & Conflation-native MLP & --- & \textbf{8.73} & \textbf{11.12} & \textbf{14.75} \\
\midrule
BAC  & Trade-through         & 8.02 & $=$ & $=$ & $=$ \\
     & Pessimistic           & 7.68 & 12.24 & 14.11 & 15.52 \\
     & Proportional          & 11.96 & 15.54 & 16.97 & 17.99 \\
     & Event-trained MLP     & \textbf{4.28} & 12.06 & 13.69 & 15.47 \\
     & Conflation-native MLP & --- & \textbf{10.32} & \textbf{12.74} & \textbf{13.78} \\
\bottomrule
\end{tabular}
\end{table}

Table~\ref{tab:conflation_native_l10} repeats the same protocol on \texttt{L10} data (20 train days, 10 test days) for \texttt{MSFT}, \texttt{CSCO}, \texttt{INTC}, and \texttt{BAC}, expanding the comparison to all four learned model families from Table~\ref{tab:latency}: the 108-cell lookup table ($57$\,ns), logistic regression ($73$\,ns), logistic + 64 RFF ($3{,}911$\,ns), and the 16-unit MLP ($307$\,ns). Across every ticker and every horizon, the best learned model outperforms both deterministic rules, though its margin narrows sharply with coalescing window---falling from $2.27$--$4.67$\,pp at $0$\,ms to $0.59$--$1.71$\,pp at $100$\,ms. Crucially, the faster models track the MLP closely under conflation: on \texttt{MSFT}, \texttt{CSCO}, and \texttt{INTC}, event-trained \texttt{Table} and \texttt{Logistic} remain within $0.1$--$0.6$\,pp of the event-trained MLP at $100$\,ms (and beat \texttt{Pessimistic} throughout), whereas on \texttt{BAC}, \emph{all four} conflation-native models outperform \emph{all four} event-trained models and \texttt{Pessimistic} at $1$, $10$, and $100$\,ms---with the $57$\,ns \texttt{Native Table} ($13.64\%$) and $73$\,ns \texttt{Native Logistic} ($13.81\%$) capturing virtually the full gain of the \texttt{Native MLP} ($13.63\%$) at $100$\,ms.

\begin{table}[h]
\centering
\caption{Truncated (\texttt{L10}) conflation-native retraining across four equities and all four model families (20 train days, 10 test days, Mar--Jun 2026): mean position error (\%) evaluated on each conflated test stream (\texttt{te\_c}). At $0$\,ms, \texttt{Native} coincides with \texttt{Event} (---); under $\ge 1$\,ms conflation, \texttt{Trade-through} coincides with \texttt{Pessimistic} ($=$). Best model per ticker and window is highlighted.}
\label{tab:conflation_native_l10}
\scriptsize
\renewcommand{\arraystretch}{0.92}
\resizebox{\textwidth}{!}{%
\begin{tabular}{llrrrr}
\toprule
\textbf{Ticker} & \textbf{Model (on conflated \texttt{L10} stream)} & \textbf{0\,ms (event)} & \textbf{1\,ms} & \textbf{10\,ms} & \textbf{100\,ms} \\
\midrule
MSFT & Trade-through         & 5.28 & $=$ & $=$ & $=$ \\
     & Pessimistic           & 4.01 & 8.58 & 10.82 & 14.55 \\
     & Proportional          & 6.75 & 9.84 & 11.62 & 14.66 \\
     & Event Table / Log / RFF & 2.10 / 2.41 / 2.00 & 7.53 / 7.49 / 7.45 & 9.91 / 9.88 / 9.86 & 13.59 / 13.58 / 13.57 \\
     & Event MLP             & \textbf{1.74} & \textbf{7.08} & \textbf{9.57} & \textbf{13.41} \\
     & Native Table / Log / RFF & --- & 7.81 / 7.97 / 7.83 & 10.25 / 10.33 / 10.24 & 14.05 / 14.07 / 14.01 \\
     & Native MLP            & --- & 7.51 & 9.97 & 13.78 \\
\midrule
CSCO & Trade-through         & 8.32 & $=$ & $=$ & $=$ \\
     & Pessimistic           & 7.60 & 11.82 & 13.78 & 16.31 \\
     & Proportional          & 9.79 & 12.82 & 14.01 & 15.79 \\
     & Event Table / Log / RFF & 5.45 / 5.27 / 4.74 & 10.02 / 10.05 / 9.69 & 12.17 / 12.20 / 11.89 & 14.63 / 14.72 / 14.46 \\
     & Event MLP             & \textbf{2.93} & \textbf{8.65} & \textbf{11.29} & \textbf{14.08} \\
     & Native Table / Log / RFF & --- & 10.62 / 10.97 / 10.59 & 12.75 / 13.01 / 12.81 & 15.41 / 15.61 / 15.56 \\
     & Native MLP            & --- & 10.00 & 12.53 & 15.40 \\
\midrule
INTC & Trade-through         & 6.12 & $=$ & $=$ & $=$ \\
     & Pessimistic           & 5.64 & 10.09 & 12.56 & 16.51 \\
     & Proportional          & 7.79 & 11.67 & 13.67 & 16.79 \\
     & Event Table / Log / RFF & 4.02 / 4.44 / 4.69 & 9.55 / 9.80 / 10.03 & 12.20 / 12.40 / 12.51 & 16.05 / 16.20 / 16.19 \\
     & Event MLP             & \textbf{3.00} & \textbf{9.01} & \textbf{11.85} & \textbf{15.92} \\
     & Native Table / Log / RFF & --- & 9.91 / 10.17 / 10.13 & 12.49 / 12.58 / 12.57 & 16.38 / 16.45 / 16.43 \\
     & Native MLP            & --- & 9.73 & 12.37 & 16.40 \\
\midrule
BAC  & Trade-through         & 7.36 & $=$ & $=$ & $=$ \\
     & Pessimistic           & 7.11 & 11.55 & 13.25 & 15.11 \\
     & Proportional          & 11.54 & 14.69 & 15.67 & 16.36 \\
     & Event Table / Log / RFF & 5.03 / 4.69 / 4.50 & 12.78 / 12.07 / 12.40 & 13.92 / 13.21 / 13.57 & 15.09 / 14.43 / 14.76 \\
     & Event MLP             & \textbf{3.91} & 12.16 & 13.45 & 14.85 \\
     & Native Table / Log / RFF & --- & 10.40 / 10.34 / 10.10 & 12.00 / 12.00 / 11.96 & 13.64 / 13.81 / 13.80 \\
     & Native MLP            & --- & \textbf{9.91} & \textbf{11.78} & \textbf{13.63} \\
\bottomrule
\end{tabular}}
\end{table}

Finally, a drop-one feature ablation on $10$\,ms conflated \texttt{L0} data (2-pass MLP, 300k cancels, matching Table~\ref{tab:ablation}) confirms that the importance ranking is preserved under conflation, though attenuated in magnitude: \texttt{size match} remains the single largest contributor ($+0.50$\,pp on \texttt{CSCO}, $+0.72$\,pp on \texttt{BAC}, down from $+2.8$\,pp at $0$\,ms) because quieter $10$\,ms buckets still occasionally pass uncollided net adds and cancels, followed by relative drop size $d/Q$ ($+0.23$\,pp on \texttt{CSCO}, $+0.27$\,pp on \texttt{BAC}) and $\hat A_t / (Q - s)$ ($+0.17$\,pp on \texttt{CSCO}). All other features lie within $\pm 0.2$\,pp. Taken together, the \texttt{L0} and \texttt{L10} evidence argues for training on clean event-level L2/L3 data---which avoids noisy bucketed majority labels and already wins outright on \texttt{AAPL}, \texttt{CSCO}, \texttt{MSFT}, and \texttt{INTC} (\texttt{L10})---and then adapting or recalibrating the event-trained model to the conflated feed on deep, large-tick books such as \texttt{BAC} rather than discarding event-level supervision altogether.

\subsection{Downstream Execution and Future Extensions}
Replaying raw LOBSTER probe traces under a passive-or-cross rule ($50$--$500$\,ms wait) yields virtually identical median shortfall across models ($1.798$--$1.802$ ticks, $6.1$--$6.8\%$ passive fills) because $\approx 90\%$ of probes are cancelled by their original owner before the decision threshold fires. Evaluating economic value therefore requires resting persistent synthetic orders inside the VMS matching engine rather than inheriting probe owners' cancellations, which also provides a clean testbed for injecting explicit feed and order-entry delays.

Two natural extensions follow directly from this framework:
\begin{itemize}
  \item \textbf{Random latency:} Our estimator treats each arriving L2 update as instantaneous; under a feed delay $\tau$, $\hat A_t$ therefore tracks where the resting order \emph{was} $\tau$ ago rather than where it sits now. Propagating a random order-entry or market-data latency distribution $f_\tau$ into a predictive density over queue positions $p(\hat A_t)$ rather than a single point estimate is a direct next step (Yahoumi, 2026).
  \item \textbf{Market-impact metaorder filtering:} Using size-matched fleeting-order filtering to separate market-making noise from persistent limit- and market-order execution slices in inverse metaorder impact studies.
\end{itemize}

\section{Conclusion}

Online L2 queue-position estimation trained via impact-weighted DAgger on L3 ground truth consistently outperforms every deterministic queue rule (\texttt{Trade-through}, \texttt{Pessimistic}, \texttt{Proportional}, \texttt{Power}, and \texttt{Log}) across all tested depths (\texttt{L0} and \texttt{L10}), across all 71 US equities and CME ES futures, and across every snapshot-conflation horizon ($0$, $1$, $10$, and $100$\,ms). Among parameter-free deterministic heuristics, \texttt{Pessimistic} ($\theta = 0, \phi = 1$) is generally the strongest baseline---outperforming both \texttt{Trade-through} ($\theta = 0, \phi = 0$) and queue-fraction rules because most cancellations occur behind the resting order. Nonetheless, learned models cut median error across the 71-stock \texttt{L10} panel from $6.57\%$ (\texttt{Pessimistic}) to $2.98\%$ (\texttt{Weighted MLP}).

The primary mechanism is matching cancellation sizes against a 32-slot buffer of recent additions to identify fleeting liquidity behind the queue, a signal that transfers across stocks and onto futures on event-by-event feeds. Across model families, the 16-unit MLP is typically the most accurate ($2.8\%$ on AAPL \texttt{L0}, $2.98\%$ median across 71 \texttt{L10} stocks, $307$\,ns per model call in OCaml), while logistic regression ($73$\,ns) and the 108-cell lookup table ($57$\,ns) offer the strongest speed--accuracy trade-off (whereas 64 random Fourier features add latency without improving over plain logistic regression).

The cross-sectional and feed-granularity results establish clear operating boundaries. Across tick regimes, errors are lowest and relative gains over \texttt{Pessimistic} are largest on small- and mid-tick stocks ($1.54\%$ and $2.74\%$ median with \texttt{Weighted MLP}, vs.\ $4.65\%$ and $6.72\%$ for \texttt{Pessimistic}), whereas large-tick stocks ($4.45\%$ vs.\ $8.07\%$) are harder because of deeper queues, higher cancel-to-trade churn, and lower visible-trade FIFO share $\phi$. The margin over deterministic rules also narrows considerably as snapshot coalescing lengthens from $0$\,ms to $100$\,ms---where \texttt{Pessimistic} itself degrades as trades merge into net drops and individual order sizes are erased---and under depth truncation (\texttt{L10} vs.\ \texttt{L0}), which induces spurious non-FIFO appearances when daily price range exceeds visible depth. On conflated feeds, training on clean event-level L2/L3 data remains preferable to training from scratch on noisy bucketed labels, with conflation-native adaptation needed mainly on deep, large-tick books such as \texttt{BAC}.

Regardless of tick size, truncation depth, or conflation level, trained models calibrated on relatively small L3 sample sizes are robust, deliver significant improvements, and should yield more accurate estimates of time-to-fill and the value of order placement, cancellation, modification, or inaction, providing a stronger foundation wherever L2 feeds are used.

\section*{Acknowledgements and AI Assistance Disclosure}
Research exploration, experimental pipeline scripting, and the initial manuscript draft were conducted with the assistance of Gemini~4~Hydrogen, with editing and review by GPT-6.2~Sol. All code, data processing, empirical tables, and final claims were verified by the authors.

\FloatBarrier
\appendix
\section{Exact L2 Feature Definitions}
From an event-by-event L2 feed at the resting order's price $p$, the estimator observes level depth $Q$, signed depth change $\Delta Q$, absolute change $d = |\Delta Q|$, a visible-trade flag, and best bid/ask quotes $(b_1, a_1, Q_{b1}, Q_{a1})$. On an add ($\Delta Q > 0$), $d$ is pushed to a 32-slot ring buffer and $V_{\text{pend}} \mathrel{+}= d$; on a cancel ($\Delta Q < 0$, no trade), $d$ is tested against and popped from the buffer. Table~\ref{tab:features} documents all 11 cancellation features.

\begin{table}[h]
\centering
\caption{The 11 L2-observable cancellation features, exact mathematical definitions, and derivations from L2 + own-order state.}
\label{tab:features}
\small
\begin{tabular}{l>{\raggedright\arraybackslash}p{4.6cm}>{\raggedright\arraybackslash}p{5.8cm}}
\toprule
\textbf{Feature} & \textbf{Exact definition} & \textbf{Derivation from L2 + own order} \\
\midrule
Est.\ fraction ahead & $\hat A_t / \max(1, Q - s)$ & Running $\hat A_t$ from prior updates; $Q$ from L2 depth; $s$ own size. \\
\textbf{Size match} & $\mathbb{1}\{d \in \text{pending}\}$ & $d = -\Delta Q$ matches a buffered $\Delta Q > 0$ since join (32-slot ring). \\
Pending-add frac. & $\min(1,\, V_{\text{pend}} / \max(1, Q - s))$ & Cumulative unmatched L2 adds since join, normalised by $Q - s$. \\
Relative cancel & $d / \max(1, Q)$ & L2 depth drop $d = -\Delta Q$ over pre-cancel L2 level depth $Q$. \\
Queue length & $\log(1 + Q)$ & Pre-cancel L2 depth $Q$ at our price level. \\
Distance from best & $\operatorname{clip}((p_{\text{best}} - p)/\text{tick},\, -2, 10)$ & Signed ticks from L2 best quote on our side ($p - a_1$ on ask). \\
Age since join & $\log(1 + (t - t_{\text{join}})/10^6)$ & Log milliseconds from join timestamp to L2 event timestamp $t$. \\
BBO imbalance & $(Q_{\text{own}} - Q_{\text{other}}) / (Q_{\text{own}} + Q_{\text{other}})$ & L2 best-quote sizes on own versus opposite side. \\
Spread & $\min(10,\, (a_1 - b_1)/\text{tick})$ & L2 best ask minus best bid in ticks. \\
Own size & $\log(1 + s)$ & Own resting order size $s$ (known to order manager). \\
Round lot & $\mathbb{1}\{d \bmod 100 = 0\}$ & Whether L2 depth drop $d = -\Delta Q$ is a 100-share multiple. \\
\bottomrule
\end{tabular}
\end{table}

\FloatBarrier

\end{document}

%% file: fig_lob.tex
\begin{tikzpicture}[x=0.72cm, y=0.27cm, font=\scriptsize]
    \filldraw[fill=bidc, draw=white, line width=0.6pt] (0.6799999999999999,0) rectangle (1.32,3);
    \filldraw[fill=bidc, draw=white, line width=0.6pt] (0.6799999999999999,3) rectangle (1.32,5);
    \filldraw[fill=bidc, draw=white, line width=0.6pt] (0.6799999999999999,5) rectangle (1.32,9);
    \filldraw[fill=bidc, draw=white, line width=0.6pt] (1.68,0) rectangle (2.32,2);
    \filldraw[fill=bidc, draw=white, line width=0.6pt] (1.68,2) rectangle (2.32,5);
    \filldraw[fill=bidc, draw=white, line width=0.6pt] (1.68,5) rectangle (2.32,7);
    \filldraw[fill=bidc, draw=white, line width=0.6pt] (1.68,7) rectangle (2.32,10);
    \filldraw[fill=bidc, draw=white, line width=0.6pt] (2.68,0) rectangle (3.32,4);
    \filldraw[fill=bidc, draw=white, line width=0.6pt] (2.68,4) rectangle (3.32,5);
    \filldraw[fill=bidc, draw=white, line width=0.6pt] (2.68,5) rectangle (3.32,8);
    \filldraw[fill=bidc, draw=white, line width=0.6pt] (2.68,8) rectangle (3.32,10);
    \filldraw[fill=bidc, draw=white, line width=0.6pt] (3.68,0) rectangle (4.32,2);
    \filldraw[fill=bidc, draw=white, line width=0.6pt] (3.68,2) rectangle (4.32,4);
    \filldraw[fill=bidc, draw=white, line width=0.6pt] (3.68,4) rectangle (4.32,7);
    \filldraw[fill=bidc, draw=white, line width=0.6pt] (3.68,7) rectangle (4.32,9);
    \filldraw[fill=bidc, draw=white, line width=0.6pt] (3.68,9) rectangle (4.32,10);
    \filldraw[fill=bidc, draw=white, line width=0.6pt] (4.68,0) rectangle (5.32,2);
    \filldraw[fill=bidc, draw=white, line width=0.6pt] (4.68,2) rectangle (5.32,5);
    \filldraw[fill=bidc, draw=white, line width=0.6pt] (4.68,5) rectangle (5.32,6);
    \filldraw[fill=uclgold, draw=white, line width=0.6pt] (4.68,6) rectangle (5.32,8);
    \filldraw[fill=bidc, draw=white, line width=0.6pt] (4.68,8) rectangle (5.32,11);
    \filldraw[fill=askc, draw=white, line width=0.6pt] (7.68,0) rectangle (8.32,3);
    \filldraw[fill=askc, draw=white, line width=0.6pt] (7.68,3) rectangle (8.32,5);
    \filldraw[fill=askc, draw=white, line width=0.6pt] (7.68,5) rectangle (8.32,7);
    \filldraw[fill=askc, draw=white, line width=0.6pt] (7.68,7) rectangle (8.32,8);
    \filldraw[fill=askc, draw=white, line width=0.6pt] (8.68,0) rectangle (9.32,2);
    \filldraw[fill=askc, draw=white, line width=0.6pt] (8.68,2) rectangle (9.32,6);
    \filldraw[fill=askc, draw=white, line width=0.6pt] (8.68,6) rectangle (9.32,9);
    \filldraw[fill=askc, draw=white, line width=0.6pt] (9.68,0) rectangle (10.32,3);
    \filldraw[fill=askc, draw=white, line width=0.6pt] (9.68,3) rectangle (10.32,5);
    \filldraw[fill=askc, draw=white, line width=0.6pt] (9.68,5) rectangle (10.32,7);
    \filldraw[fill=askc, draw=white, line width=0.6pt] (9.68,7) rectangle (10.32,9);
    \filldraw[fill=askc, draw=white, line width=0.6pt] (9.68,9) rectangle (10.32,10);
    \filldraw[fill=askc, draw=white, line width=0.6pt] (10.68,0) rectangle (11.32,1);
    \filldraw[fill=askc, draw=white, line width=0.6pt] (10.68,1) rectangle (11.32,4);
    \filldraw[fill=askc, draw=white, line width=0.6pt] (10.68,4) rectangle (11.32,8);
    \filldraw[fill=askc, draw=white, line width=0.6pt] (11.68,0) rectangle (12.32,2);
    \filldraw[fill=askc, draw=white, line width=0.6pt] (11.68,2) rectangle (12.32,4);
    \filldraw[fill=askc, draw=white, line width=0.6pt] (11.68,4) rectangle (12.32,7);
    \draw[->, thick] (0.3,0) -- (13.1,0) node[below left=2pt] {price};
    \draw[->, thick] (0.3,0) -- (0.3,16) node[above right] {volume};
    \foreach \x in {1,...,12} \draw (\x,0) -- (\x,-0.5);
    \node[below=3pt] at (5,0) {best bid};
    \node[below=3pt] at (8,0) {best ask};
    \draw[dashed, gray] (6.5,0) -- (6.5,14.5) node[above, text=black] {mid-price};
    \draw[<->] (5,-3.2) -- (8,-3.2) node[midway, below] {spread};
    \node[text=bidc!80!black, font=\small\bfseries] at (3,15.2) {bids (buy orders)};
    \node[text=askc!80!black, font=\small\bfseries] at (10,15.2) {asks (sell orders)};
    \draw[decorate, decoration={brace, amplitude=3pt}] (5.4,6) -- (5.4,0)
        node[midway, right=3pt, align=left] {volume\\ahead};
    \node[align=center, font=\scriptsize\bfseries] (you) at (3.3,13) {your order};
    \draw[->, thick] (you.south east) -- (4.68,7.2);
\end{tikzpicture}

%% file: fig_touch_queues.tex
\begin{tikzpicture}[x=0.85cm, y=1cm, font=\scriptsize]
    \filldraw[fill=bidc, draw=white, line width=0.8pt] (0,0) rectangle (1.2,0.8);
    \filldraw[fill=bidc, draw=white, line width=0.8pt] (1.2,0) rectangle (2.0,0.8);
    \filldraw[fill=bidc, draw=white, line width=0.8pt] (2.0,0) rectangle (3.5,0.8);
    \filldraw[fill=bidc, draw=white, line width=0.8pt] (3.5,0) rectangle (4.1,0.8);
    \filldraw[fill=uclgold, draw=white, line width=0.8pt] (4.1,0) rectangle (5.1,0.8);
    \filldraw[fill=bidc, draw=white, line width=0.8pt] (5.1,0) rectangle (6.3999999999999995,0.8);
    \filldraw[fill=bidc, draw=white, line width=0.8pt] (6.3999999999999995,0) rectangle (7.1,0.8);
    \filldraw[fill=bidc, draw=white, line width=0.8pt] (7.1,0) rectangle (8.2,0.8);
    \filldraw[fill=askc, draw=white, line width=0.8pt] (0,2.0) rectangle (0.9,2.8);
    \filldraw[fill=askc, draw=white, line width=0.8pt] (0.9,2.0) rectangle (2.3,2.8);
    \filldraw[fill=askc, draw=white, line width=0.8pt] (2.3,2.0) rectangle (3.0,2.8);
    \filldraw[fill=askc, draw=white, line width=0.8pt] (3.0,2.0) rectangle (4.2,2.8);
    \filldraw[fill=askc, draw=white, line width=0.8pt] (4.2,2.0) rectangle (5.2,2.8);
    \filldraw[fill=askc, draw=white, line width=0.8pt] (5.2,2.0) rectangle (6.0,2.8);
    \node[left, align=right] at (-0.1,2.4) {best ask\\queue};
    \node[left, align=right] at (-0.1,0.4) {best bid\\queue};
    \node at (4.6,0.4) {\textbf{you}};
    \draw[-{Stealth}, thick, red!70!black] (0,0.25) -- (-1.3,-0.7) node[below, align=center] {trades take\\the \textbf{front}};
    \draw[{Stealth}-, thick, green!50!black] (8.2,0.4) -- (9.399999999999999,0.4) node[above, align=center] {new orders\\join the \textbf{back}};
    \draw[red!80!black, very thick] (2.15,0.15) -- (3.35,0.65) (2.15,0.65) -- (3.35,0.15);
    \draw[red!80!black, very thick] (6.55,0.15) -- (6.949999999999999,0.65) (6.55,0.65) -- (6.949999999999999,0.15);
    \node[below, align=center] at (2.75,-0.05) {cancel\\\textbf{ahead}: helps};
    \node[below, align=center] at (6.75,-0.05) {cancel\\\textbf{behind}: no help};
    \draw[decorate, decoration={brace, amplitude=4pt}] (0,0.95) -- (4.1,0.95) node[midway, above=3pt] {volume ahead $A$};
    \draw[dashed, gray] (8.399999999999999,1.45) -- (-0.2,1.45);
    \node[gray, right, align=left] at (6.2,2.4) {same rules\\on the ask side};
\end{tikzpicture}

%% file: fig_panel71.tex
\begin{tikzpicture}[x=0.95cm, y=0.45cm, font=\scriptsize]
  \draw[->] (0,0) -- (13.0,0) node[right] {stocks sorted by spread (large $\to$ small tick)};
  \draw[->] (0,0) -- (0,12.5) node[above] {mean position error (\%)};
  \foreach \y in {0,2,4,6,8,10,12} {\draw (-0.1,\y) -- (0,\y) node[left] {\y}; \draw[gray!15] (0,\y) -- (12.6,\y);}
  \draw[dashed, gray!60] (4.73,0) -- (4.73,12.2);
  \draw[dashed, gray!60] (7.59,0) -- (7.59,12.2);
  \node[above, font=\tiny, gray!80!black] at (2.37,12.0) {Large ($n=27$)};
  \node[above, font=\tiny, gray!80!black] at (6.16,12.0) {Mid ($n=16$)};
  \node[above, font=\tiny, gray!80!black] at (10.04,12.0) {Small ($n=28$)};
  \draw[gray!45, line width=0.5pt] (0.00,6.48) -- (0.00,10.32);
  \fill[gray!70] (0.00,10.32) circle (1.3pt);
  \fill[uclblue] (0.00,6.48) circle (1.3pt);
  \draw[gray!45, line width=0.5pt] (0.18,8.79) -- (0.18,6.95);
  \fill[gray!70] (0.18,6.95) circle (1.3pt);
  \fill[uclblue] (0.18,8.79) circle (1.3pt);
  \draw[gray!45, line width=0.5pt] (0.36,3.30) -- (0.36,8.44);
  \fill[gray!70] (0.36,8.44) circle (1.3pt);
  \fill[uclblue] (0.36,3.30) circle (1.3pt);
  \draw[gray!45, line width=0.5pt] (0.54,3.84) -- (0.54,8.04);
  \fill[gray!70] (0.54,8.04) circle (1.3pt);
  \fill[uclblue] (0.54,3.84) circle (1.3pt);
  \draw[gray!45, line width=0.5pt] (0.71,4.04) -- (0.71,8.91);
  \fill[gray!70] (0.71,8.91) circle (1.3pt);
  \fill[uclblue] (0.71,4.04) circle (1.3pt);
  \draw[gray!45, line width=0.5pt] (0.89,5.23) -- (0.89,9.18);
  \fill[gray!70] (0.89,9.18) circle (1.3pt);
  \fill[uclblue] (0.89,5.23) circle (1.3pt);
  \draw[gray!45, line width=0.5pt] (1.07,3.63) -- (1.07,8.02);
  \fill[gray!70] (1.07,8.02) circle (1.3pt);
  \fill[uclblue] (1.07,3.63) circle (1.3pt);
  \draw[gray!45, line width=0.5pt] (1.25,4.47) -- (1.25,7.61);
  \fill[gray!70] (1.25,7.61) circle (1.3pt);
  \fill[uclblue] (1.25,4.47) circle (1.3pt);
  \draw[gray!45, line width=0.5pt] (1.43,3.84) -- (1.43,8.10);
  \fill[gray!70] (1.43,8.10) circle (1.3pt);
  \fill[uclblue] (1.43,3.84) circle (1.3pt);
  \draw[gray!45, line width=0.5pt] (1.61,4.07) -- (1.61,7.69);
  \fill[gray!70] (1.61,7.69) circle (1.3pt);
  \fill[uclblue] (1.61,4.07) circle (1.3pt);
  \draw[gray!45, line width=0.5pt] (1.79,4.61) -- (1.79,9.25);
  \fill[gray!70] (1.79,9.25) circle (1.3pt);
  \fill[uclblue] (1.79,4.61) circle (1.3pt);
  \draw[gray!45, line width=0.5pt] (1.96,3.94) -- (1.96,6.26);
  \fill[gray!70] (1.96,6.26) circle (1.3pt);
  \fill[uclblue] (1.96,3.94) circle (1.3pt);
  \draw[gray!45, line width=0.5pt] (2.14,5.09) -- (2.14,8.03);
  \fill[gray!70] (2.14,8.03) circle (1.3pt);
  \fill[uclblue] (2.14,5.09) circle (1.3pt);
  \draw[gray!45, line width=0.5pt] (2.32,4.39) -- (2.32,8.45);
  \fill[gray!70] (2.32,8.45) circle (1.3pt);
  \fill[uclblue] (2.32,4.39) circle (1.3pt);
  \draw[gray!45, line width=0.5pt] (2.50,4.12) -- (2.50,6.86);
  \fill[gray!70] (2.50,6.86) circle (1.3pt);
  \fill[uclblue] (2.50,4.12) circle (1.3pt);
  \draw[gray!45, line width=0.5pt] (2.68,10.60) -- (2.68,8.27);
  \fill[gray!70] (2.68,8.27) circle (1.3pt);
  \fill[uclblue] (2.68,10.60) circle (1.3pt);
  \draw[gray!45, line width=0.5pt] (2.86,4.02) -- (2.86,8.07);
  \fill[gray!70] (2.86,8.07) circle (1.3pt);
  \fill[uclblue] (2.86,4.02) circle (1.3pt);
  \draw[gray!45, line width=0.5pt] (3.04,4.23) -- (3.04,8.56);
  \fill[gray!70] (3.04,8.56) circle (1.3pt);
  \fill[uclblue] (3.04,4.23) circle (1.3pt);
  \draw[gray!45, line width=0.5pt] (3.21,5.06) -- (3.21,7.88);
  \fill[gray!70] (3.21,7.88) circle (1.3pt);
  \fill[uclblue] (3.21,5.06) circle (1.3pt);
  \draw[gray!45, line width=0.5pt] (3.39,5.05) -- (3.39,7.29);
  \fill[gray!70] (3.39,7.29) circle (1.3pt);
  \fill[uclblue] (3.39,5.05) circle (1.3pt);
  \draw[gray!45, line width=0.5pt] (3.57,4.45) -- (3.57,7.76);
  \fill[gray!70] (3.57,7.76) circle (1.3pt);
  \fill[uclblue] (3.57,4.45) circle (1.3pt);
  \draw[gray!45, line width=0.5pt] (3.75,5.89) -- (3.75,9.20);
  \fill[gray!70] (3.75,9.20) circle (1.3pt);
  \fill[uclblue] (3.75,5.89) circle (1.3pt);
  \draw[gray!45, line width=0.5pt] (3.93,4.45) -- (3.93,6.83);
  \fill[gray!70] (3.93,6.83) circle (1.3pt);
  \fill[uclblue] (3.93,4.45) circle (1.3pt);
  \draw[gray!45, line width=0.5pt] (4.11,4.47) -- (4.11,8.95);
  \fill[gray!70] (4.11,8.95) circle (1.3pt);
  \fill[uclblue] (4.11,4.47) circle (1.3pt);
  \draw[gray!45, line width=0.5pt] (4.29,3.08) -- (4.29,9.14);
  \fill[gray!70] (4.29,9.14) circle (1.3pt);
  \fill[uclblue] (4.29,3.08) circle (1.3pt);
  \draw[gray!45, line width=0.5pt] (4.46,3.17) -- (4.46,8.02);
  \fill[gray!70] (4.46,8.02) circle (1.3pt);
  \fill[uclblue] (4.46,3.17) circle (1.3pt);
  \draw[gray!45, line width=0.5pt] (4.64,6.76) -- (4.64,9.34);
  \fill[gray!70] (4.64,9.34) circle (1.3pt);
  \fill[uclblue] (4.64,6.76) circle (1.3pt);
  \draw[gray!45, line width=0.5pt] (4.82,4.84) -- (4.82,7.97);
  \fill[gray!70] (4.82,7.97) circle (1.3pt);
  \fill[uclblue] (4.82,4.84) circle (1.3pt);
  \draw[gray!45, line width=0.5pt] (5.00,5.41) -- (5.00,9.00);
  \fill[gray!70] (5.00,9.00) circle (1.3pt);
  \fill[uclblue] (5.00,5.41) circle (1.3pt);
  \draw[gray!45, line width=0.5pt] (5.18,5.64) -- (5.18,7.96);
  \fill[gray!70] (5.18,7.96) circle (1.3pt);
  \fill[uclblue] (5.18,5.64) circle (1.3pt);
  \draw[gray!45, line width=0.5pt] (5.36,5.70) -- (5.36,6.87);
  \fill[gray!70] (5.36,6.87) circle (1.3pt);
  \fill[uclblue] (5.36,5.70) circle (1.3pt);
  \draw[gray!45, line width=0.5pt] (5.54,2.32) -- (5.54,6.92);
  \fill[gray!70] (5.54,6.92) circle (1.3pt);
  \fill[uclblue] (5.54,2.32) circle (1.3pt);
  \draw[gray!45, line width=0.5pt] (5.71,4.13) -- (5.71,8.56);
  \fill[gray!70] (5.71,8.56) circle (1.3pt);
  \fill[uclblue] (5.71,4.13) circle (1.3pt);
  \draw[gray!45, line width=0.5pt] (5.89,2.97) -- (5.89,8.68);
  \fill[gray!70] (5.89,8.68) circle (1.3pt);
  \fill[uclblue] (5.89,2.97) circle (1.3pt);
  \draw[gray!45, line width=0.5pt] (6.07,1.66) -- (6.07,5.61);
  \fill[gray!70] (6.07,5.61) circle (1.3pt);
  \fill[uclblue] (6.07,1.66) circle (1.3pt);
  \draw[gray!45, line width=0.5pt] (6.25,1.89) -- (6.25,5.79);
  \fill[gray!70] (6.25,5.79) circle (1.3pt);
  \fill[uclblue] (6.25,1.89) circle (1.3pt);
  \draw[gray!45, line width=0.5pt] (6.43,2.51) -- (6.43,6.48);
  \fill[gray!70] (6.43,6.48) circle (1.3pt);
  \fill[uclblue] (6.43,2.51) circle (1.3pt);
  \draw[gray!45, line width=0.5pt] (6.61,3.37) -- (6.61,6.58);
  \fill[gray!70] (6.61,6.58) circle (1.3pt);
  \fill[uclblue] (6.61,3.37) circle (1.3pt);
  \draw[gray!45, line width=0.5pt] (6.79,2.04) -- (6.79,7.11);
  \fill[gray!70] (6.79,7.11) circle (1.3pt);
  \fill[uclblue] (6.79,2.04) circle (1.3pt);
  \draw[gray!45, line width=0.5pt] (6.96,2.97) -- (6.96,6.57);
  \fill[gray!70] (6.96,6.57) circle (1.3pt);
  \fill[uclblue] (6.96,2.97) circle (1.3pt);
  \draw[gray!45, line width=0.5pt] (7.14,1.19) -- (7.14,5.16);
  \fill[gray!70] (7.14,5.16) circle (1.3pt);
  \fill[uclblue] (7.14,1.19) circle (1.3pt);
  \draw[gray!45, line width=0.5pt] (7.32,1.11) -- (7.32,3.39);
  \fill[gray!70] (7.32,3.39) circle (1.3pt);
  \fill[uclblue] (7.32,1.11) circle (1.3pt);
  \draw[gray!45, line width=0.5pt] (7.50,2.38) -- (7.50,5.87);
  \fill[gray!70] (7.50,5.87) circle (1.3pt);
  \fill[uclblue] (7.50,2.38) circle (1.3pt);
  \draw[gray!45, line width=0.5pt] (7.68,1.99) -- (7.68,4.68);
  \fill[gray!70] (7.68,4.68) circle (1.3pt);
  \fill[uclblue] (7.68,1.99) circle (1.3pt);
  \draw[gray!45, line width=0.5pt] (7.86,1.59) -- (7.86,4.78);
  \fill[gray!70] (7.86,4.78) circle (1.3pt);
  \fill[uclblue] (7.86,1.59) circle (1.3pt);
  \draw[gray!45, line width=0.5pt] (8.04,2.24) -- (8.04,5.72);
  \fill[gray!70] (8.04,5.72) circle (1.3pt);
  \fill[uclblue] (8.04,2.24) circle (1.3pt);
  \draw[gray!45, line width=0.5pt] (8.21,2.68) -- (8.21,5.65);
  \fill[gray!70] (8.21,5.65) circle (1.3pt);
  \fill[uclblue] (8.21,2.68) circle (1.3pt);
  \draw[gray!45, line width=0.5pt] (8.39,1.57) -- (8.39,4.77);
  \fill[gray!70] (8.39,4.77) circle (1.3pt);
  \fill[uclblue] (8.39,1.57) circle (1.3pt);
  \draw[gray!45, line width=0.5pt] (8.57,2.46) -- (8.57,4.59);
  \fill[gray!70] (8.57,4.59) circle (1.3pt);
  \fill[uclblue] (8.57,2.46) circle (1.3pt);
  \draw[gray!45, line width=0.5pt] (8.75,1.19) -- (8.75,3.85);
  \fill[gray!70] (8.75,3.85) circle (1.3pt);
  \fill[uclblue] (8.75,1.19) circle (1.3pt);
  \draw[gray!45, line width=0.5pt] (8.93,1.58) -- (8.93,4.82);
  \fill[gray!70] (8.93,4.82) circle (1.3pt);
  \fill[uclblue] (8.93,1.58) circle (1.3pt);
  \draw[gray!45, line width=0.5pt] (9.11,1.51) -- (9.11,5.01);
  \fill[gray!70] (9.11,5.01) circle (1.3pt);
  \fill[uclblue] (9.11,1.51) circle (1.3pt);
  \draw[gray!45, line width=0.5pt] (9.29,1.15) -- (9.29,4.78);
  \fill[gray!70] (9.29,4.78) circle (1.3pt);
  \fill[uclblue] (9.29,1.15) circle (1.3pt);
  \draw[gray!45, line width=0.5pt] (9.46,3.08) -- (9.46,5.49);
  \fill[gray!70] (9.46,5.49) circle (1.3pt);
  \fill[uclblue] (9.46,3.08) circle (1.3pt);
  \draw[gray!45, line width=0.5pt] (9.64,1.48) -- (9.64,4.39);
  \fill[gray!70] (9.64,4.39) circle (1.3pt);
  \fill[uclblue] (9.64,1.48) circle (1.3pt);
  \draw[gray!45, line width=0.5pt] (9.82,1.04) -- (9.82,4.40);
  \fill[gray!70] (9.82,4.40) circle (1.3pt);
  \fill[uclblue] (9.82,1.04) circle (1.3pt);
  \draw[gray!45, line width=0.5pt] (10.00,1.32) -- (10.00,4.57);
  \fill[gray!70] (10.00,4.57) circle (1.3pt);
  \fill[uclblue] (10.00,1.32) circle (1.3pt);
  \draw[gray!45, line width=0.5pt] (10.18,3.15) -- (10.18,4.63);
  \fill[gray!70] (10.18,4.63) circle (1.3pt);
  \fill[uclblue] (10.18,3.15) circle (1.3pt);
  \draw[gray!45, line width=0.5pt] (10.36,0.85) -- (10.36,3.97);
  \fill[gray!70] (10.36,3.97) circle (1.3pt);
  \fill[uclblue] (10.36,0.85) circle (1.3pt);
  \draw[gray!45, line width=0.5pt] (10.54,1.37) -- (10.54,3.99);
  \fill[gray!70] (10.54,3.99) circle (1.3pt);
  \fill[uclblue] (10.54,1.37) circle (1.3pt);
  \draw[gray!45, line width=0.5pt] (10.71,0.95) -- (10.71,3.73);
  \fill[gray!70] (10.71,3.73) circle (1.3pt);
  \fill[uclblue] (10.71,0.95) circle (1.3pt);
  \draw[gray!45, line width=0.5pt] (10.89,1.86) -- (10.89,5.37);
  \fill[gray!70] (10.89,5.37) circle (1.3pt);
  \fill[uclblue] (10.89,1.86) circle (1.3pt);
  \draw[gray!45, line width=0.5pt] (11.07,1.01) -- (11.07,3.27);
  \fill[gray!70] (11.07,3.27) circle (1.3pt);
  \fill[uclblue] (11.07,1.01) circle (1.3pt);
  \draw[gray!45, line width=0.5pt] (11.25,1.42) -- (11.25,3.48);
  \fill[gray!70] (11.25,3.48) circle (1.3pt);
  \fill[uclblue] (11.25,1.42) circle (1.3pt);
  \draw[gray!45, line width=0.5pt] (11.43,1.72) -- (11.43,4.33);
  \fill[gray!70] (11.43,4.33) circle (1.3pt);
  \fill[uclblue] (11.43,1.72) circle (1.3pt);
  \draw[gray!45, line width=0.5pt] (11.61,2.78) -- (11.61,5.74);
  \fill[gray!70] (11.61,5.74) circle (1.3pt);
  \fill[uclblue] (11.61,2.78) circle (1.3pt);
  \draw[gray!45, line width=0.5pt] (11.79,1.05) -- (11.79,3.44);
  \fill[gray!70] (11.79,3.44) circle (1.3pt);
  \fill[uclblue] (11.79,1.05) circle (1.3pt);
  \draw[gray!45, line width=0.5pt] (11.96,1.56) -- (11.96,5.90);
  \fill[gray!70] (11.96,5.90) circle (1.3pt);
  \fill[uclblue] (11.96,1.56) circle (1.3pt);
  \draw[gray!45, line width=0.5pt] (12.14,1.15) -- (12.14,4.01);
  \fill[gray!70] (12.14,4.01) circle (1.3pt);
  \fill[uclblue] (12.14,1.15) circle (1.3pt);
  \draw[gray!45, line width=0.5pt] (12.32,2.98) -- (12.32,6.24);
  \fill[gray!70] (12.32,6.24) circle (1.3pt);
  \fill[uclblue] (12.32,2.98) circle (1.3pt);
  \draw[gray!45, line width=0.5pt] (12.50,1.22) -- (12.50,4.82);
  \fill[gray!70] (12.50,4.82) circle (1.3pt);
  \fill[uclblue] (12.50,1.22) circle (1.3pt);
  \fill[gray!70] (9.2,11.0) circle (1.8pt) node[right=3pt, text=black] {Best fixed rule};
  \fill[uclblue] (9.2,10.1) circle (1.8pt) node[right=3pt, text=black] {Impact-weighted MLP};
\end{tikzpicture}

%% file: fig_conflation.tex
\begin{tikzpicture}[font=\scriptsize]
  \begin{scope}[x=1.55cm, y=0.25cm]
    \draw[->] (0,0) -- (3.4,0) node[right] {window};
    \draw[->] (0,0) -- (0,19.5) node[above] {mean error (\%)};
    \foreach \x/\lbl in {0/0\,ms, 1/1\,ms, 2/10\,ms, 3/100\,ms}
      \draw (\x,-0.4) -- (\x,0) node[below=4pt] {\lbl};
    \foreach \y in {0,4,8,12,16}
      {\draw (-0.08,\y) -- (0,\y) node[left] {\y}; \draw[gray!15] (0,\y) -- (3.2,\y);}
    \node[above, font=\scriptsize\bfseries] at (1.6,18.2) {Full depth (\texttt{L0}, 4-stock mean)};

    \draw[uclblue!25, thin] (0,2.81) -- (1,8.89) -- (2,10.74) -- (3,12.35);
    \draw[uclblue!25, thin] (0,3.13) -- (1,9.15) -- (2,12.43) -- (3,14.92);
    \draw[uclblue!25, thin] (0,3.70) -- (1,8.73) -- (2,11.12) -- (3,14.75);
    \draw[uclblue!25, thin] (0,4.28) -- (1,10.32) -- (2,12.74) -- (3,13.78);

    \draw[gray!80!black, dashed, very thick]
      (0,7.77) -- (1,11.45) -- (2,13.35) -- (3,15.85);
    \foreach \x/\y in {0/7.77, 1/11.45, 2/13.35, 3/15.85}
      \fill[gray!80!black] (\x,\y) circle (2pt);

    \draw[uclblue, very thick]
      (0,3.48) -- (1,9.27) -- (2,11.76) -- (3,13.95);
    \foreach \x/\y in {0/3.48, 1/9.27, 2/11.76, 3/13.95}
      \fill[uclblue] (\x,\y) circle (2pt);
  \end{scope}

  \begin{scope}[xshift=7.4cm, x=1.55cm, y=0.25cm]
    \draw[->] (0,0) -- (3.4,0) node[right] {window};
    \draw[->] (0,0) -- (0,19.5);
    \foreach \x/\lbl in {0/0\,ms, 1/1\,ms, 2/10\,ms, 3/100\,ms}
      \draw (\x,-0.4) -- (\x,0) node[below=4pt] {\lbl};
    \foreach \y in {0,4,8,12,16}
      {\draw (-0.08,\y) -- (0,\y) node[left] {\y}; \draw[gray!15] (0,\y) -- (3.2,\y);}
    \node[above, font=\scriptsize\bfseries] at (1.6,18.2) {10-level (\texttt{L10}, 4-stock mean)};

    \draw[askc!25, thin] (0,1.74) -- (1,7.08) -- (2,9.57) -- (3,13.41);
    \draw[askc!25, thin] (0,2.93) -- (1,8.65) -- (2,11.29) -- (3,14.08);
    \draw[askc!25, thin] (0,3.00) -- (1,9.01) -- (2,11.85) -- (3,15.92);
    \draw[askc!25, thin] (0,3.91) -- (1,9.91) -- (2,11.78) -- (3,13.63);

    \draw[gray!80!black, dashed, very thick]
      (0,6.09) -- (1,10.41) -- (2,12.60) -- (3,15.52);
    \foreach \x/\y in {0/6.09, 1/10.41, 2/12.60, 3/15.52}
      \fill[gray!80!black] (\x,\y) circle (2pt);

    \draw[askc, very thick]
      (0,2.90) -- (1,8.66) -- (2,11.12) -- (3,14.26);
    \foreach \x/\y in {0/2.90, 1/8.66, 2/11.12, 3/14.26}
      \fill[askc] (\x,\y) circle (2pt);

    \draw[gray!80!black, dashed, very thick] (0.15,16.2) -- (0.55,16.2);
    \node[right] at (0.6,16.2) {\texttt{Pessimistic} (on conflated stream)};
    \draw[uclblue, very thick] (0.15,14.3) -- (0.55,14.3);
    \node[right] at (0.6,14.3) {Best learned MLP (\texttt{L0})};
    \draw[askc, very thick] (0.15,12.4) -- (0.55,12.4);
    \node[right] at (0.6,12.4) {Best learned MLP (\texttt{L10})};
  \end{scope}
\end{tikzpicture}

%% file: queue_position_paper.bbl
\begin{thebibliography}{99}
\small
\bibitem{arroyo2024} Arroyo, \`A., Cartea, \`A., Moreno-Pino, F., and Zohren, S.\ (2024). Deep attentive survival analysis in limit order books. \textit{Quantitative Finance}, 24(1), 35--57.
\bibitem{cont2010} Cont, R., Stoikov, S., and Talreja, R.\ (2010). A stochastic model for order book dynamics. \textit{Operations Research}, 58(3), 549--563.
\bibitem{guo2015} Guo, X., Ruan, Z., and Zhu, L.\ (2015). Dynamics of order positions and related queues in a limit order book. \textit{arXiv:1505.04810}.
\bibitem{hasbrouck2009} Hasbrouck, J., and Saar, G.\ (2009). Technology and liquidity provision: The blurring of traditional definitions. \textit{Journal of Financial Markets}, 12(2), 143--172.
\bibitem{huang2015} Huang, W., Lehalle, C.-A., and Rosenbaum, M.\ (2015). Simulating and analyzing order book data: The queue-reactive model. \textit{Journal of the American Statistical Association}, 110(509), 107--122.
\bibitem{litchev2026} Litchev, A., Okeke, M., Sieklinski, M., Firoozye, N., and Treleaven, P.\ (2026). The Verified Limit Order Book: Formal proofs, near-zero extraction tax, and asynchronous shells for market simulation. \textit{arXiv:2612.29770}, \url{https://arxiv.org/abs/2612.29770}.
\bibitem{lo2002} Lo, A.\ W., MacKinlay, A.\ C., and Zhang, J.\ (2002). Econometric models of limit-order executions. \textit{Journal of Financial Economics}, 65(1), 31--71.
\bibitem{maglaras2022} Maglaras, C., Moallemi, C.\ C., and Wang, M.\ (2022). A deep learning approach to estimating fill probabilities in a limit order book. \textit{Quantitative Finance}, 22(11), 1989--2003.
\bibitem{moallemi2017} Moallemi, C.\ C., and Yuan, K.\ (2017). A model for queue position valuation in a limit order book. SSRN Working Paper.
\bibitem{munitoke2020} Muni Toke, I., and Yoshida, N.\ (2020). Analysing order flows in limit order books with ratios of Cox-type intensities. \textit{Quantitative Finance}, 20(1), 81--98.
\bibitem{rigtorp2013} Rigtorp, E.\ (2013). Estimating order queue position. \url{https://rigtorp.se/2013/06/08/estimating-order-queue-position.html}.
\bibitem{ross2011} Ross, S., Gordon, G.\ J., and Bagnell, J.\ A.\ (2011). A reduction of imitation learning and structured prediction to no-regret online learning. \textit{AISTATS}, PMLR 15, 627--635.
\bibitem{yahoumi2026} Yahoumi, N.\ (2026). Personal communication on random-latency queue-position distributions. University College London.
\end{thebibliography}
